\documentclass[aps,prb,reprint,amsmath,amssymb,superscriptaddress,longbibliography,floatfix]{revtex4-2}
\usepackage{amsthm}
\usepackage{dsfont}
\usepackage{graphicx}
\usepackage{microtype}
\usepackage[
pdftitle={Invertibility and the variational bound in neural canonical transformations for fermions at finite temperature},
colorlinks = {true},
linkcolor = {blue},
citecolor = {blue},
urlcolor = {blue}
]{hyperref}

\newcommand{\reals}{\mathbb{R}}
\DeclareMathOperator*{\Tr}{Tr}
\DeclareMathOperator*{\sgn}{sgn}

\newtheoremstyle{aps}{\topsep}{\topsep}{\normalfont}{\parindent}{\itshape}{.}{ }{}
\theoremstyle{aps}
\newtheorem{theorem}{Theorem}
\newtheorem{proposition}{Proposition}

\begin{document}

\title{Invertibility and the variational bound in neural canonical transformations for fermions at finite temperature}

\author{Sam Cochran}
\email[Contact author: ]{samco@umich.edu}
\altaffiliation[Present address: ]{Sygaldry Technologies Inc., Ann Arbor, MI, USA.}
\affiliation{Department of Mathematics, University of Michigan, Ann Arbor, Michigan, USA}
\author{James Stokes}
\affiliation{Department of Mathematics, University of Michigan, Ann Arbor, Michigan, USA}
\author{Shravan Veerapaneni}
\affiliation{Department of Mathematics, University of Michigan, Ann Arbor, Michigan, USA}

\begin{abstract}
We study invertibility in neural canonical transformations, which apply a learned coordinate map to orthonormal base states to model interacting fermions at finite temperature. An invertible map keeps the transformed states orthonormal, which guarantees that the ensemble free energy is an upper bound on the exact value. Continuous normalizing flows (CNFs) are invertible by construction but require solving an ordinary differential equation; unconstrained residual networks avoid this cost but are not invertible in general. We show that the bound is no longer guaranteed once such a network develops a fold, where its Jacobian determinant changes sign. Past a generic fold, the ensemble free energy and the variance of its Monte Carlo estimate are infinite; if the free energy remains finite, we bound how far it can fall below the exact value. We observe that training drives the network toward folds, as its Jacobian determinant shrinks to build the Coulomb hole. For two electrons, we construct an invertible pair map with two parameters that provides the hole directly. In a two-dimensional harmonic trap, residual networks fold at strong coupling for two electrons and at every coupling tested for four electrons. When composed with the pair map, the network stays well away from a fold; at the strongest coupling, the error in the free energy falls by about a quarter, and the variance of its estimate by a factor of over 100. With the pair map, a CNF can also replace the residual network with matching accuracy and a guaranteed bound.
\end{abstract}

\maketitle

\section{Introduction}

The equilibrium properties of a quantum system at finite temperature are determined by its thermal state, which is a mixture of ground and excited states. For interacting fermions, computing this state directly is intractable beyond small systems, since the dimension of the Hilbert space grows exponentially with the number of particles. An alternative is to minimize the free energy over a parametrized family of mixed states, which gives an upper bound on the exact free energy. This requires estimates of both the energy and the entropy of the mixture. As in variational Monte Carlo for ground states \cite{foulkes2001}, the energy can be written as an expectation over the positions of the particles, and estimated by averaging over samples of these positions. The entropy presents an additional challenge, since it depends on the full spectrum of the density matrix and is therefore difficult to estimate in general.

For ground states, where the entropy plays no role, accurate results have been obtained using neural quantum states, in which a neural network represents the wavefunction. First proposed for spin systems \cite{carleo-troyer-2017}, they have since been extended to electrons by architectures such as FermiNet \cite{ferminet} and Psiformer \cite{psiformer} (see Ref.~\cite{hermann2023review} for a review). They are typically sampled using Markov chain Monte Carlo methods. Normalizing flows provide an alternative \cite{freedman2024theoretical, cochran2026cnf}, in which an invertible transformation of the particle coordinates, known as a flow, is learned and applied to a fixed base wavefunction. Samples from the base can then be mapped to exact samples from the transformed wavefunction. At finite temperature, a single wavefunction is not sufficient, and the mixture itself must be represented. For lattice systems, this has been done by using neural networks to represent the density matrix or its purification \cite{irikura2020, nomura2021, nys2025}.

For fermions in continuous space, Ref.~\cite{neural-canonical} introduced the neural canonical transformation, which applies a learned coordinate map to a whole set of base states instead of a single one. The base states are chosen to be orthonormal, and a second model provides the probabilities of the transformed states in the ensemble. As long as the transformed states remain orthonormal, the entropy depends only on these probabilities and can be estimated efficiently. Applications include quantum dots \cite{neural-canonical}, the two-dimensional electron gas \cite{electron-gas} and dense hydrogen \cite{li2025hugoniot}.

This approach relies on the coordinate map being invertible. If it is, then the neural canonical transformation is unitary, so the states remain orthonormal and the free energy of the ensemble is an upper bound on the exact value. If it is not, then the states can overlap. The entropy of the probabilities treats overlapping states as distinct, so it overestimates the entropy of the mixture, and the free energy can in principle fall below the exact value. Reference~\cite{neural-canonical} guarantees invertibility by using a continuous normalizing flow (CNF), which requires the numerical solution of an ordinary differential equation for each sample. References~\cite{electron-gas, li2025hugoniot} avoid this cost by using a residual network instead. The authors of Ref.~\cite{electron-gas} point out that such a network is not guaranteed to be invertible. In image classification, unconstrained residual networks have been found to be invertible after training on some datasets but not on others \cite{behrmann2019}, which suggests that the outcome depends on the problem. To our knowledge, whether invertibility is lost during training has not been examined in detail for neural canonical transformations.

In this paper, we examine how invertibility can be lost, why training can lead to this, and how it can be prevented. \emph{First}, we show that for a residual network, orthogonality is lost when the network develops a fold, where its Jacobian determinant changes sign. Past a generic fold, the free energy of the ensemble is infinite; in cases where it remains finite, we bound how far it can fall below the exact value. Monte Carlo estimates, however, are always finite, and may show no sign of a fold if few samples fall near it. Since their true variance is infinite, their error bars can be unreliable, and an underestimate remains possible. \emph{Second}, we identify a tendency of training to drive the Jacobian determinant toward zero, which we call fold pressure. We attribute it primarily to the Coulomb hole, which is the suppression of the probability of finding two electrons close together due to their repulsion. \emph{Third}, for two electrons, we construct the pair map, an invertible coordinate map with two trainable parameters which provides the Coulomb hole directly. It adapts a transformation used in nuclear physics \cite{feldmeier1998} such that its Jacobian determinant gives a Jastrow factor with the correct Coulomb cusp, without breaking orthogonality.

Numerical experiments with electrons in a two-dimensional harmonic trap support this picture. For two electrons, the Jacobian determinant of a residual network approaches zero as the interaction becomes stronger, and the network folds at strong coupling. Since the exact free energy is available in this case, we can compare it with the estimate. We do not observe an underestimate, but at the strongest coupling the sample variance of the free energy estimate is more than 100 times larger than with the pair map. With the pair map, the Jacobian determinant of the network instead remains above 0.5, and at the strongest coupling the error in the free energy is reduced by about a quarter. A CNF can replace the residual network at about twice the cost per update. The two agree in free energy to within $0.005\,\omega$, where $\omega$ is the level spacing of the trap, and the CNF guarantees the variational bound. For four electrons, without the pair map, the residual network folds at every coupling tested. We emphasize that these systems were chosen in order to study fold pressure, and that our results are not an assessment of those in Refs.~\cite{electron-gas, li2025hugoniot}, which consider different systems (see Sec.~\ref{sec:discussion}).

The paper is organized as follows. Section~\ref{sec:preliminaries} reviews the variational formulation and the construction of the states. Section~\ref{sec:folds} defines folds, analyzes their consequences and explains the origin of fold pressure. Section~\ref{sec:methods} describes the system and the models, and Sec.~\ref{sec:results} presents the numerical results. Section~\ref{sec:discussion} discusses implications, limitations and future directions, and Sec.~\ref{sec:conclusion} concludes.

\section{Preliminaries}\label{sec:preliminaries}

\subsection{Stochastic variational formulation of the Gibbs ensemble}\label{sec:finite-temp}

Consider a quantum system described by a Hamiltonian $H$ acting on a Hilbert space $\mathcal{H}$. The thermodynamic properties of the system at temperature $T$ are encoded in the thermal density operator (Gibbs state) $\rho_\beta = e^{-\beta H}/Z$, where $\beta = 1/T$ is the inverse temperature, and $Z = \Tr(e^{-\beta H})$ denotes the partition function, which we assume to be finite. The Gibbs state can be characterized variationally as the unique minimizer of the free energy functional
\begin{equation}\label{eq:free_energy}
    F(\rho) = E(\rho) - T S_\textrm{vN}(\rho),
\end{equation}
where $\rho$ is a density operator with energy $E(\rho)=\Tr(\rho H)$ and von Neumann entropy $S_\textrm{vN}(\rho)=-\Tr(\rho \log \rho)$. In other words, any density operator $\rho$ satisfies
\begin{equation}\label{eq:gibbs_variational}
    F(\rho) \geq F(\rho_\beta) = -T \log Z.
\end{equation}

Computing $\rho_\beta$ directly for correlated quantum systems in high dimensions is generically intractable because of the curse of dimensionality. The variational formulation above suggests an alternative that remains practical in high dimensions. One can minimize \eqref{eq:free_energy} over a variational class of density operators by stochastic approximation, using Monte Carlo estimates in place of exact expectations \cite{neural-canonical, electron-gas}. To begin, recall that the most general density operator is expressed in terms of an ensemble $\mu=\{(p_j,|\Psi_j\rangle)\}_{j \in I}$ indexed by the set $I$,
\begin{subequations}\label{eq:density}
\begin{align}
    \rho_\mu & = \sum_{j \in I} p_j  P_{\Psi_j},  \\
    P_{\Psi_j} & = \frac{\vert \Psi_{j} \rangle \langle \Psi_{j} \vert}{\langle \Psi_j | \Psi_j \rangle},
\end{align}
\end{subequations}
where $p_j \geq 0$, $\sum_{j \in I} p_j = 1$, and $\{|\Psi_j\rangle\}_{j \in I}$ is a family of nonzero Hilbert space vectors. Optimization over the space of density operators can thus be reformulated as optimization over the space of ensembles.

Now consider the problem of stochastic estimation of the free energy. Evaluating \eqref{eq:free_energy} requires the von Neumann entropy of $\rho_\mu$, which is a function of its eigenvalues. For a general ensemble these differ from the probabilities $p_j$ and are not readily available, so the entropy is difficult to estimate by sampling. It is therefore convenient to define a coarse-grained free energy as a function of the ensemble,
\begin{equation}\label{eq:f_ens}
    F_\textrm{ens}(\mu) = E(\rho_\mu) - TS(p),
\end{equation}
in which the von Neumann entropy is replaced by the Shannon entropy $S(p) = -\sum_{j \in I} p_j \log p_j$ of the probability mass function $p = \{p_j\}_{j \in I}$.

The advantage of $F_\textrm{ens}$ is that it can be written as an expectation value. For each $j \in I$, let $\Psi_j(x) = \langle x \vert \Psi_j \rangle$ denote the wavefunction of $|\Psi_j\rangle$ in the position representation, and let
\begin{equation}\label{eq:born}
    \pi_j(x) = \frac{\vert \Psi_j(x) \vert^2}{\langle \Psi_j \vert \Psi_j \rangle}
\end{equation}
denote the associated Born probability density. Then simple rearrangements show that
\begin{equation}\label{eq:free_energy_estimator}
    F_\textrm{ens}(\mu)=\displaystyle \mathop{\mathbb{E}}_{j \sim p} \Bigg[
    \mathop{\mathbb{E}}_{x \sim \pi_j} 
    \bigg[
    \frac{(H \Psi_j)(x)}{\Psi_j(x)}
    \bigg]
    +
    T \log p_j
    \Bigg].
\end{equation}

This implies that $F_\textrm{ens}$ can be estimated by sampling from $p$ and $\pi_j$, without computing the eigenvalues of $\rho_\mu$. Given samples $(j_m, x_m)_{m = 1}^n$, where $j_m \sim p$ and $x_m \sim \pi_{j_m}$, the Monte Carlo estimate of $F_\textrm{ens}$ is
\begin{equation}\label{eq:f_mc}
    \begin{aligned}
        \hat F_\textrm{MC} &= \frac{1}{n} \sum_{m=1}^{n} F_\textrm{loc}(j_m, x_m), \\
        F_\textrm{loc}(j, x) &= \frac{(H\Psi_j)(x)}{\Psi_j(x)} + T \log p_j,
    \end{aligned}
\end{equation}
where we refer to $F_\textrm{loc}$ as the local free energy. We write $F_\textrm{exact} = F(\rho_\beta)$ for the exact free energy.

The disadvantage of $F_\textrm{ens}$ is that it is not an upper bound on $F(\rho_\beta)$ in general. The von Neumann entropy of a mixture of pure states is at most the Shannon entropy of its weights, $S_\textrm{vN}(\rho_\mu) \leq S(p)$, with equality when the states are orthogonal \cite{nielsen-chuang}. It follows that
\begin{equation}\label{eq:entropy_bound}
    F_\textrm{ens}(\mu) \leq F(\rho_\mu) \geq F(\rho_\beta),
\end{equation}
so the quantities $F_\textrm{ens}(\mu)$ and $F(\rho_\beta)$ are generically incomparable. If, however, the vectors $\{ \vert \Psi_j \rangle \}_{j \in I}$ comprising the ensemble $\mu$ form an orthogonal set, then $F_\textrm{ens}(\mu) = F(\rho_\mu)$ and we obtain the variational bound
\begin{equation}\label{eq:variational_bound_ens}
    F_\textrm{ens}(\mu) \geq F(\rho_\beta).
\end{equation}
If orthogonality fails, then the variational bound \eqref{eq:variational_bound_ens} is no longer guaranteed, and optimizing \eqref{eq:free_energy_estimator} over the choice of ensemble could underestimate $F(\rho_\beta)$ \cite{li2025hugoniot}. In Sec.~\ref{sec:folds} we bound the size of this underestimate for the ensembles considered in this work.

\subsection{Transformed bases}\label{sec:neural-ensemble}

In practice, minimizing \eqref{eq:free_energy_estimator} requires ans\"atze for the probabilities $p$ and the wavefunctions $\Psi_j$. One approach \cite{neural-canonical, electron-gas} is to jointly train two separate models to represent these functions. The model for $p$ must represent a discrete probability distribution, possibly with infinite support, and must provide both samples $j \sim p$ and the corresponding normalized probabilities $p_j$, which appear in \eqref{eq:free_energy_estimator} through the term $T \log p_j$. Autoregressive neural networks are a natural choice for this task \cite{electron-gas, li2025hugoniot}.

The model for $\Psi_j$ must provide samples $x \sim \pi_j$, where $\pi_j$ is the Born density \eqref{eq:born}, and must allow $(H\Psi_j)(x)/\Psi_j(x)$ to be evaluated at these samples. In addition, the wavefunctions $\Psi_j$ must remain orthogonal as the model parameters are trained, so that the variational bound \eqref{eq:variational_bound_ens} holds. Consider now a system of $N$ particles in $d$ dimensions with Hamiltonian $H = -\frac{1}{2}\nabla^2 + U$, where $U$ is the potential. A natural approach is to start from a simple orthonormal basis $\{\Phi_j\}_{j \in I}$ of wavefunctions in $L^2(\reals^{Nd})$ and apply a parametrized unitary operator.

This operator can be constructed from a change of coordinates \cite{cranmer2019, neural-canonical}. Let $f : \reals^{Nd} \to \reals^{Nd}$ be a \emph{coordinate map} from the physical coordinates $x$ of the particles to base coordinates $z = f(x)$. This map induces a linear operator $V_f$ on wavefunctions, defined by
\begin{equation}\label{eq:flow}
    (V_f \Phi)(x) = \Phi\big(f(x)\big) \big| {\det J_f(x)}\big|^{1/2},
\end{equation}
where $J_f(x)$ denotes the Jacobian of $f$. We call $\Phi_j$ the base states and $\Psi_j = V_f \Phi_j$ the transformed states. Following Refs.~\cite{neural-canonical, electron-gas}, we call $V_f$ a \emph{neural canonical transformation} when $f$ is represented by a neural network with parameters $\theta$. For simplicity, we leave the dependence of $f$ on $\theta$ implicit.

The definition of $V_f$ does not require $f$ to be invertible. In the case where $f$ is invertible and both $f$ and $f^{-1}$ are locally Lipschitz, we call $f$ a normalizing \emph{flow}. This includes the usual case where $f$ is a diffeomorphism \cite{flows-review, papamakarios2021}. If $f$ is a flow, then $V_f$ is invertible with inverse $V_{f^{-1}}$, and the change of variables $z = f(x)$ gives
\begin{equation}\label{eq:isometry}
    \begin{aligned}
        \langle V_f \Phi | V_f \Phi' \rangle &= \int \overline{\Phi(f(x))}\, \Phi'(f(x)) \, \big|{\det J_f(x)}\big| \, dx \\
        &= \int \overline{\Phi(z)}\, \Phi'(z) \, dz = \langle \Phi | \Phi' \rangle.
    \end{aligned}
\end{equation}
The operator $V_f$ is therefore unitary \cite{cranmer2019, neural-canonical}, and the transformed states inherit the following two properties from the base states.
\begin{enumerate}
    \item[(i)] They are normalized, and if $f^{-1}$ can be computed then they can be sampled exactly, since a sample $z \sim |\Phi_j|^2$ yields a sample $x = f^{-1}(z) \sim |\Psi_j|^2$ \cite{papamakarios2021, cochran2026cnf}.
    \item[(ii)] They are mutually orthogonal, so the variational bound \eqref{eq:variational_bound_ens} holds.
\end{enumerate}
If $f$ is not invertible, then both properties can fail. The loss of (i) means that the transformed states are instead typically sampled using Markov chain Monte Carlo methods \cite{electron-gas}, which do not require them to be normalized but have drawbacks compared with sampling a flow (see Sec.~\ref{sec:discussion}). The loss of (ii) is more consequential, since without it the variational bound \eqref{eq:variational_bound_ens} is not guaranteed.

\subsection{Flows and residual maps}\label{sec:flows}

The properties above rest on the invertibility of the coordinate map $f$, which must be maintained as $\theta$ is trained. There are several ways to construct $f$ so that it is invertible for all values of $\theta$. A continuous normalizing flow (CNF) \cite{chen2018node} defines $f$ as the time-one map of an ordinary differential equation $dy/dt = v_\theta(y)$. For a globally Lipschitz vector field $v_\theta$, unique solutions exist and can be integrated backwards in time. The flow $f$ is therefore invertible for every $\theta$, up to the tolerance of the numerical solver. The cost of this guarantee is that the differential equation must be solved for each evaluation of $f$. CNFs have been used for fermions at finite temperature in Ref.~\cite{neural-canonical} and for ground states in Ref.~\cite{cochran2026cnf}; see also Ref.~\cite{stokes2023} for flow-based variational Monte Carlo with bosons. Residual flows \cite{behrmann2019, chen2019residual} compose maps of the form $x + g_\theta(x)$ and constrain the Lipschitz constant of each $g_\theta$ to be less than one, which guarantees a unique inverse but limits how strongly each map can deform the coordinates. They have been used to construct orthonormal bases for molecular vibrations \cite{saleh2025}.

The cost of a CNF and the constraint of a residual flow can both be avoided by using what we call an \emph{unconstrained residual map}, or residual map for short: $f(x) = x + g_\theta(x)$, where $g_\theta$ is a neural network with no constraint on its Lipschitz constant. This is the form of the electron coordinate map in Refs.~\cite{electron-gas, li2025hugoniot}, where $g_\theta$ is composed of FermiNet layers \cite{ferminet}. Without the Lipschitz constraint, however, $f$ is not guaranteed to be invertible. The authors of Ref.~\cite{electron-gas} note this point, and report stable training in practice.

\section{Folds}\label{sec:folds}

\subsection{Definition of a fold}\label{sec:fold-def}

We now introduce language to describe how far a coordinate map is from being invertible. For locally Lipschitz $f$, let $N_f(z) = \big|\{x : f(x) = z\}\big|$ denote the number of preimages of $z$, which we call the multiplicity. If $f$ is invertible, then $N_f = 1$ everywhere; if $N_f(z) \neq 1$ for some $z$, then invertibility is lost at $z$. In Sec.~\ref{sec:bound} we use the multiplicity to bound how far $F_\textrm{ens}$ can fall below $F(\rho_\beta)$. First, we show that it determines whether $V_f$ preserves inner products (see Ref.~\cite{saleh-iske} for related results).
\begin{proposition}\label{prop:unitary}
    Let $f$ be locally Lipschitz. Then $V_f$ preserves inner products if and only if $N_f(z) = 1$ for almost every $z$.
\end{proposition}
\begin{proof}
    We repeat the calculation in \eqref{eq:isometry}, using the area formula \cite{hajlasz1993} in place of the change of variables. This gives
    \begin{equation}\label{eq:area}
        \langle V_f \Phi | V_f \Phi' \rangle = \int \overline{\Phi(z)}\, \Phi'(z) \, N_f(z) \, dz,
    \end{equation}
    which equals $\langle \Phi | \Phi' \rangle$ for all $\Phi$ and $\Phi'$ if and only if $N_f = 1$ almost everywhere.
\end{proof}

For a residual map, this condition can be stated in terms of the Jacobian. We call the set where $\det J_f < 0$ the \emph{folded region}, and we say that $f$ has a \emph{fold} where $\det J_f$ changes sign, after the fold singularity of a smooth map \cite{whitney1955}. Figure~\ref{fig:ho_toy}(a) shows an example of a fold in one dimension.
\begin{proposition}\label{prop:folds}
    Let $f(x) = x + g(x)$, where $g$ is bounded and Lipschitz. Then $f$ is onto, so $N_f \geq 1$ everywhere. If $\det J_f \geq 0$ almost everywhere, then $N_f = 1$ almost everywhere. Otherwise, $N_f \geq 3$ on a set of positive measure. In particular, $V_f$ preserves inner products if and only if $\det J_f \geq 0$ almost everywhere.
\end{proposition}
The proof is given in Appendix~\ref{app:proofs}.

\subsection{Effect on the exact free energy}\label{sec:bound}

We first consider the effect of a fold on the transformed states $\Psi_j$. Setting $\Phi = \Phi_j$ and $\Phi' = \Phi_k$ in \eqref{eq:area} and recalling that the base states are orthonormal, we obtain
\begin{equation}\label{eq:gram}
    \langle \Psi_j | \Psi_k \rangle = \delta_{jk} + \int \overline{\Phi_j(z)}\, \Phi_k(z) \, \big(N_f(z) - 1\big) \, dz.
\end{equation}
The transformed states thus lose orthogonality only through the region where $N_f > 1$, and the size of the overlaps depends on the weight that the base states carry there.

When orthogonality is lost, $F_\textrm{ens}$ can fall below $F(\rho_\beta)$. The following result, proven in Appendix~\ref{app:proofs}, shows that the amount by which it can do so is controlled by the multiplicity.
\begin{theorem}\label{thm:bound}
    Let $f$ be locally Lipschitz with $N_f \geq 1$ almost everywhere, and let $N_{\max}$ denote the essential supremum of $N_f$. Then for any ensemble $\mu = \{(p_j, |\Psi_j\rangle)\}_{j \in I}$ of transformed states,
    \begin{equation}\label{eq:fold_bound}
        F_\textrm{ens}(\mu) \geq F(\rho_\beta) - T \log N_{\max}.
    \end{equation}
\end{theorem}

If $f$ is a flow, then $N_{\max} = 1$ and we recover the variational bound \eqref{eq:variational_bound_ens}.

A fold also affects the energies of the transformed states, through the factor $|\det J_f|^{1/2}$ in \eqref{eq:flow}. Write $D = \det J_f$, and suppose that the coordinate map $f$ and the base states $\Phi_j$ are smooth, that the second derivatives of $D$ are bounded, and that $|\Phi_j \circ f|^2$ is integrable. Up to normalization, the kinetic energy of $\Psi_j$ is $\frac{1}{2} \int |\nabla \Psi_j|^2 \, dx$. The integrand contains the term
\begin{equation}\label{eq:fold_kinetic}
    \frac{1}{8} \, |\Phi_j \circ f|^2 \, \frac{|\nabla D|^2}{|D|},
\end{equation}
which can diverge as $D \to 0$. We assume that all other terms in the integrand are integrable. If $D \geq 0$ everywhere, then $|\nabla D|^2$ is at most proportional to $D$ (see Appendix~\ref{app:energy}). In this case \eqref{eq:fold_kinetic} is bounded by a multiple of $|\Phi_j \circ f|^2$, so its contribution to the energy remains finite as the map approaches a fold. If instead $D$ changes sign, then $\nabla D$ and $\Phi_j \circ f$ are generically nonzero on the surface $D = 0$. Then \eqref{eq:fold_kinetic} is inversely proportional to the distance from this surface, so its integral diverges logarithmically and the energy of $\Psi_j$ is infinite.

The exact $F_\textrm{ens}$ is therefore infinite past a generic fold, and lies above $F(\rho_\beta)$. It can fall below $F(\rho_\beta)$ only in exceptional cases, where $\nabla D$ or $\Phi_j \circ f$ vanishes on the surface $D = 0$ and the energies remain finite. In these cases, Theorem~\ref{thm:bound} bounds how far it can fall.

\subsection{Effect on estimates}\label{sec:estimates}

The preceding results concern the exact value of $F_\textrm{ens}$, but in practice $F_\textrm{ens}$ is estimated from finitely many samples. Because $|\Psi_j|^2$ vanishes at a fold, samples are rarely drawn nearby, where the local energy $(H\Psi_j)(x)/\Psi_j(x)$ has the largest magnitude. The sample average is always finite, and typically grows only logarithmically with the number of samples (see Appendix~\ref{app:energy}).

The effect of a fold on an estimate therefore depends on where the fold occurs. If the base states $\Phi_j$ carry little weight in the region where $N_f > 1$, then the overlaps \eqref{eq:gram} are small, few samples are drawn near the fold, and the estimate may be almost unaffected. However, this is not guaranteed. Past a generic fold, the local energy has infinite mean, and hence infinite variance, so the error bars of the estimate are not reliable, and Theorem~\ref{thm:bound} does not apply even up to statistical error. An underestimate of $F(\rho_\beta)$ is thus possible in principle, and it need not be apparent from the estimate that a fold has formed.

\subsection{Example: a fold in the harmonic oscillator}\label{sec:toy}

\begin{figure*}[!t]
    \centering
    \includegraphics[width=\textwidth]{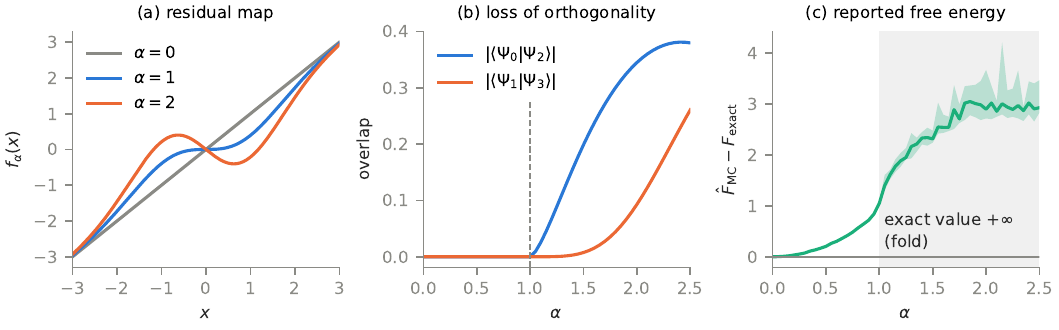}
    \caption{Effect of a fold on the transformed states and on the free energy estimate, for a particle in a one-dimensional harmonic trap with $\omega = 1$ and $T = 1$ (Sec.~\ref{sec:toy}). The base states are the exact eigenstates, and the coordinate map is the residual map \eqref{eq:f_alpha} with a single parameter $\alpha$. The map has a fold where its Jacobian determinant $\det J_f$ changes sign (Sec.~\ref{sec:fold-def}). Panel (a) shows the map for three values of $\alpha$. It is invertible for $\alpha \leq 1$ and folds for $\alpha > 1$. Panel (b) shows the overlaps of two pairs of normalized transformed states as a function of $\alpha$, computed by quadrature. The dashed line marks $\alpha = 1$. Panel (c) shows the difference between the Monte Carlo estimate $\hat F_\textrm{MC}$ of the ensemble free energy $F_\textrm{ens}$ and the exact free energy $F_\textrm{exact} = F(\rho_\beta)$. The line and band show the median and interquartile range of 20 independent estimates, each using 1024 samples per state from the lowest ten transformed states. In the shaded region the map is folded and the exact value of $F_\textrm{ens}$ is infinite. Once the map folds, the transformed states are no longer orthogonal, but the estimate remains finite and does not reveal the fold.}
    \label{fig:ho_toy}
\end{figure*}

It is instructive to consider an example in which all quantities can be easily computed. We take a particle in a one-dimensional harmonic trap with $\omega = 1$, choose the base states $\Phi_j$ to be the eigenstates of $H$, and let
\begin{equation}\label{eq:f_alpha}
    f_\alpha(x) = x - \alpha x e^{-x^2/2}
\end{equation}
for $\alpha \geq 0$. This is a residual map with a bounded residual, shown in Fig.~\ref{fig:ho_toy}(a). Its derivative is smallest at the origin, where $f_\alpha'(0) = 1 - \alpha$, so $f_\alpha$ is invertible for $\alpha \leq 1$ and folds for $\alpha > 1$, with a maximum multiplicity of three. Since the base states are already exact, the identity map ($\alpha = 0$) is optimal here, and the example is intended only to illustrate the effects of a fold.

Figure~\ref{fig:ho_toy}(b) shows the overlaps $|\langle \Psi_0 | \Psi_2 \rangle|$ and $|\langle \Psi_1 | \Psi_3 \rangle|$ of the normalized transformed states. Both vanish for $\alpha \leq 1$ and become nonzero once the map folds. The second grows more slowly because $\Phi_1$ and $\Phi_3$ vanish at the origin, and so carry little weight in the region where $N_f = 3$, in accordance with \eqref{eq:gram}. Figure~\ref{fig:ho_toy}(c) shows the Monte Carlo estimate of $F_\textrm{ens}$, where for each $\alpha$ we use the probabilities $p_j$ that minimize it. The energies of the transformed states are finite for $\alpha \leq 1$ and infinite for $\alpha > 1$, but the estimate passes through $\alpha = 1$ without diverging, reaching a median of 2.9 above $F(\rho_\beta)$ at $\alpha = 2$. The estimate alone therefore does not reveal the fold. It also remains above $F(\rho_\beta)$ throughout, so there is no underestimate in this example.

\subsection{Fold pressure}\label{sec:pressure}

The preceding results apply to any quantum system. We now turn to systems of electrons, and give a reason to expect that training will move a map toward a fold. We fix the numbers of spin-up and spin-down electrons, and assume that the Hamiltonian does not act on spin. Electrons of opposite spin can then be treated as distinguishable, so the transformed states must be antisymmetric only under the exchange of electrons of the same spin. This holds if each $\Phi_j$ is antisymmetric in this sense and $f$ is equivariant under permutations of electrons of the same spin \cite{neural-canonical, freedman2024theoretical}. In this case $N_f$ is invariant under the same permutations, and Propositions~\ref{prop:unitary} and~\ref{prop:folds} also hold on the subspace of wavefunctions with this antisymmetry. A natural choice is to take each base state to be the product of one Slater determinant for the spin-up electrons and another for the spin-down electrons, constructed from non-interacting orbitals. Each state is then labeled by the orbitals $K$ occupied by the electrons of each spin, and in what follows we write $\Phi_K$ and $\Psi_K$ in place of $\Phi_j$ and $\Psi_j$.

Coulomb repulsion favors states in which $|\Psi_K|^2$ is small where two electrons approach each other. This suppression is known as the Coulomb hole. Since the base states are non-interacting, the hole must be learned by the coordinate map. For electrons of the same spin, the antisymmetry of the base states already encodes Pauli repulsion, creating a Fermi hole which the map typically needs to widen. For electrons of opposite spin, however, the base states provide no suppression at all, so the map must produce the entire hole. Since $|\Psi_K(x)|^2 = |\Phi_K(f(x))|^2 \, |\det J_f(x)|$, the most direct way to produce it is to make $\det J_f$ small near electron contact. Learning the hole thus drives the map toward a fold. In principle, the infinite energy past a generic fold should prevent the map from crossing it. In practice, however, training relies on estimates from finitely many samples, which largely miss this energy (see Sec.~\ref{sec:estimates}). Once an unconstrained residual map is close to a fold, a single training step can carry it across.

We use the term \emph{fold pressure} to denote the tendency of training to decrease the minimum of $\det J_f$ toward zero, regardless of whether the map eventually folds. Fold pressure originates in the base states and the interaction, and not in the architecture, so it is present for flows as well. The difference is that a flow cannot fold. In Sec.~\ref{sec:results} we test for fold pressure by monitoring $\det J_f$ during training.

This reasoning also suggests a remedy, which is to encode the Coulomb hole outside of the learned coordinate map $f$. In ground state calculations, this is usually done by multiplying the base state by a Jastrow factor $e^{u(x)}$ \cite{foulkes2001}. At finite temperature, however, this would destroy orthogonality, since the overlaps $\langle e^u \Phi_K | e^u \Phi_{K'} \rangle = \langle \Phi_K | e^{2u} | \Phi_{K'} \rangle$ do not vanish in general \cite{li2025hugoniot}. We instead compose $f$ with a second coordinate map $\Gamma$, which is invertible and suppresses wavefunction amplitude near contact. Invertible maps of this kind have been used in nuclear physics to describe the short-range repulsion between nucleons \cite{feldmeier1998}. Because $\Gamma$ is invertible, this approach preserves orthogonality while removing the need for $f$ to build the Coulomb hole from scratch. We construct such a map for two particles in Sec.~\ref{sec:pair-map}.

\section{Methods}\label{sec:methods}

\subsection{System and base states}\label{sec:system}

We consider $N$ electrons in a two-dimensional harmonic trap with Coulomb repulsion, a standard model of a quantum dot \cite{reimann2002}. In atomic units with $k_\mathrm{B} = 1$, the Hamiltonian is
\begin{equation}\label{eq:hamiltonian}
    \begin{aligned}
        H = {} & \sum_{i=1}^N \left( -\frac{1}{2} \nabla_i^2 + \frac{1}{2} \omega^2 |x_i|^2 \right) \\
        & + \sum_{i < j} \frac{1}{|x_i - x_j|},
    \end{aligned}
\end{equation}
where $x_i \in \reals^2$ denotes the position of electron $i$ and $\omega$ is the trap frequency. The strength of the interaction relative to the trap is measured by $\lambda_\textrm{eff} = \ell = 1/\sqrt{\omega}$, where $\ell$ is the oscillator length in units of the Bohr radius. The same system, with spin-polarized electrons, was studied in Ref.~\cite{neural-canonical} using a CNF. We instead consider unpolarized systems, since the fold pressure described in Sec.~\ref{sec:pressure} arises most strongly between electrons of opposite spin. We take $N = 2$ (one spin-up and one spin-down electron) and $N = 4$ (two of each), at couplings $\lambda_\textrm{eff} = 2$, 6 and 10 and temperature $T = \omega/2$. Energies are reported in units of the level spacing of the trap, $\omega = 1/\lambda_\textrm{eff}^2$, so that values at different couplings are comparable. For $N = 2$, the Hamiltonian separates into center of mass and relative coordinates, which allows us to compute the exact free energy $F(\rho_\beta)$ for reference (see Appendix~\ref{app:details}).

The base states $\Phi_K$ are the products of Slater determinants described in Sec.~\ref{sec:pressure}, constructed from the ten lowest eigenstates of the non-interacting trap, which make up its first four shells. This gives 100 base states for $N = 2$ and 2025 for $N = 4$. These sets are small enough that we do not need an autoregressive network. We instead assign a trainable parameter $\eta_K$ to each state and take $p_K \propto e^{\eta_K}$, which can represent any strictly positive distribution over the base states.

\subsection{Coordinate maps}\label{sec:models}

\paragraph{Residual map.} We use the unconstrained residual map $f(x) = x + g_\theta(x)$ of Sec.~\ref{sec:flows}. For $g_\theta$ we adapt the permutation-equivariant network of Ref.~\cite{electron-gas}, with two layers of width 16, for a total of 1074 parameters. It takes as input the positions, spins and separations of the electrons, and is smooth and bounded, as assumed in Sec.~\ref{sec:folds}. Its parameters are initialized such that $f$ is close to the identity. The architecture is given in Appendix~\ref{app:details}.

\paragraph{Continuous normalizing flow.} Following Ref.~\cite{cochran2026cnf}, we convert the residual map into a CNF by taking the same network $g_\theta$ as a time-independent vector field, and letting $f$ be the time-one map of $dy/dt = g_\theta(y)$. Since $g_\theta$ is Lipschitz, the variational bound \eqref{eq:variational_bound_ens} holds throughout training (see Sec.~\ref{sec:flows}).

\subsection{Pair map}\label{sec:pair-map}

The \emph{pair map} $\Gamma$ provides the Coulomb hole by changing the separation between two electrons. It adapts the central correlator of the unitary correlation operator method \cite{feldmeier1998}, which describes the short-range repulsion between nucleons by a unitary transformation of their relative distance. Going from base to physical coordinates, $\Gamma$ moves the electrons apart when they are close together, while leaving them almost unchanged when they are far apart. This reduces the probability density near contact. For two electrons of opposite spin in $d$ dimensions, let $r = |x_1 - x_2|$ denote their separation and $\bar{x} = (x_1 + x_2)/2$ their center of mass. We define the pair map by
\begin{equation}\label{eq:gamma}
    \begin{aligned}
        \Gamma(x_1, x_2) = \bigg( & \bar{x} + \frac{s(r)}{r} \, \frac{x_1 - x_2}{2}, \\
        & \bar{x} - \frac{s(r)}{r} \, \frac{x_1 - x_2}{2} \bigg),
    \end{aligned}
\end{equation}
which leaves the center of mass and the direction of $x_1 - x_2$ unchanged and sends the separation $r$ to $s(r)$. Here
\begin{equation}\label{eq:pair_map}
    \begin{aligned}
        s(r)^d &= d \int_0^r t^{d-1} e^{2u(t)} \, dt, \\
        u(r) &= -\frac{\kappa a^2}{a + r} \, e^{-(r/L)^2},
    \end{aligned}
\end{equation}
with $\kappa = 1/(d-1)$ and parameters $a, L > 0$. Since $u < 0$, we have $s(r) < r$. The integrand is positive, so $s$ is strictly increasing and unbounded, and $\Gamma$ is invertible for any choice of $a$ and $L$.

Differentiating \eqref{eq:pair_map} gives
\begin{equation}\label{eq:pair_jacobian}
    \det J_\Gamma = s'(r) \left( \frac{s(r)}{r} \right)^{d-1} = e^{2u(r)},
\end{equation}
so $V_\Gamma$ multiplies a wavefunction, evaluated at $\Gamma(x)$, by $e^{u(r)}$. This factor has the form of a Pad\'e-Jastrow factor with a Gaussian cutoff. It reduces the probability density at contact by a factor of $e^{-2\kappa a}$, and its slope $u'(0) = \kappa$ is that required by the Kato cusp condition for electrons of opposite spin \cite{foulkes2001, kato1957}. Beyond the cutoff length $L$, $\Gamma$ approaches the identity. In Ref.~\cite{feldmeier1998}, the transformation of the distance is parametrized directly and chosen to minimize the energy of light nuclei. We instead specify $s$ through its Jacobian, so that the resulting factor is of Jastrow form with the correct Coulomb cusp. A smooth coordinate map cannot produce the cusp, since $V_f \Phi_K$ is then smooth wherever $\det J_f > 0$. Without $\Gamma$, the transformed states therefore have no cusp, and $f$ can only reduce their amplitude at contact.

We compose the pair map with the coordinate map $f$, given by either the residual map or the CNF. The transformed states are then
\begin{equation}\label{eq:composition}
    \begin{aligned}
        \Psi_K(x) &= (V_{f \circ \Gamma} \, \Phi_K)(x) \\
        &= (V_f \Phi_K)\big(\Gamma(x)\big) \, e^{u(r)},
    \end{aligned}
\end{equation}
and $a$ and $L$ are optimized together with the parameters $\theta$ of $f$. Although $\Gamma$ is not smooth where electrons meet, it and its inverse are Lipschitz (see Appendix~\ref{app:contact}), so it is a flow as defined in Sec.~\ref{sec:neural-ensemble}. In particular, $V_\Gamma$ is unitary, so the overlaps between the transformed states depend only on $f$.

The analogous construction for more than two particles, in which every pair is displaced at once, can lose invertibility when several particles approach each other. We therefore use the pair map only for $N = 2$, where we compare three models: the residual map, the residual map with $\Gamma$, and the CNF with $\Gamma$. The models with $\Gamma$ are trained at $\lambda_\textrm{eff} = 6$ and 10. For $N = 4$, we use the residual map alone.

\subsection{Training and evaluation}\label{sec:training}

\paragraph{Training.} We train the parameters of $p$ and $f$ jointly to minimize $F_\textrm{ens}$, estimated by $\hat F_\textrm{MC}$. The variance of the local free energy vanishes if the transformed states are the eigenstates of $H$ and $p$ is the Gibbs distribution, so a small variance suggests that the ensemble is close to the Gibbs state, provided that the transformed states are orthogonal. The parameters of $f$ are updated using stochastic reconfiguration \cite{sorella2001}, with batches of 4096 samples. The learning rate for each run is chosen adaptively during the first 200 updates. For $N = 2$, the rate is then lowered in stages until neither the mean nor the variance of the local free energy improves further, which takes between 1600 and 3300 updates in total. For $N = 4$, the local free energy fluctuates much more strongly during training, in part because the folds are more pronounced than for $N = 2$ (see Secs.~\ref{sec:estimates} and \ref{sec:results-n4}), and this criterion does not stop the runs reliably. Since our aim in this case is only to test for folds, we instead hold the rate fixed for a total of 2000 updates rather than attempting to demonstrate convergence. After training, the parameters are frozen and $F_\textrm{ens}$ is estimated from 409{,}600 evaluation samples. Further details are given in Appendix~\ref{app:details}.

\paragraph{Sampling.} The samples are drawn using Metropolis chains \cite{metropolis, hastings}, one for each of the 4096 samples in a batch. Each chain updates both $K$ and $x$, and its stationary distribution is proportional to $p_K |\Psi_K(x)|^2$. Its marginal over $K$ is $p$ when the transformed states $\Psi_K$ are normalized. This holds only approximately for a folded map, so the estimates can be biased in this case. Before each update, every chain advances by 30 Metropolis steps from its previous sample. For the CNF, the chains are run in the base coordinates $z$ with stationary distribution $p_K |\Phi_K(z)|^2$, and the samples are mapped to $x = \Gamma^{-1}(f^{-1}(z))$. Exact sampling of $z$ is also possible in this case \cite{freedman2024theoretical}; for convenience, we use Metropolis chains for all models.

\paragraph{Detecting folds.} In order to test for folds and fold pressure, we monitor the Jacobian determinant $\det J_f$. For models with the pair map, $\det J_f$ is evaluated at $\Gamma(x)$ for each sample $x$. The Jacobian determinant of $\Gamma$ is not included: by \eqref{eq:pair_jacobian} it is always positive, so the full map $f \circ \Gamma$ folds only where $f$ does. We track the minimum of $\det J_f$ in three ways: (i) over the samples at each training update; (ii) over the evaluation samples; and (iii) using a gradient-based fold search, which looks for lower values of $\det J_f$ starting from the samples. The fold search is included because $|\Psi_K|^2$ vanishes as $\det J_f \to 0$, so samples are rarely drawn near a fold. Since the search is local, it gives an upper bound on the minimum of $\det J_f$: a negative value shows that the map has folded, while a positive value does not prove that it is invertible.

\section{Results}\label{sec:results}

\begin{figure*}[!t]
    \centering
    \includegraphics[width=\textwidth]{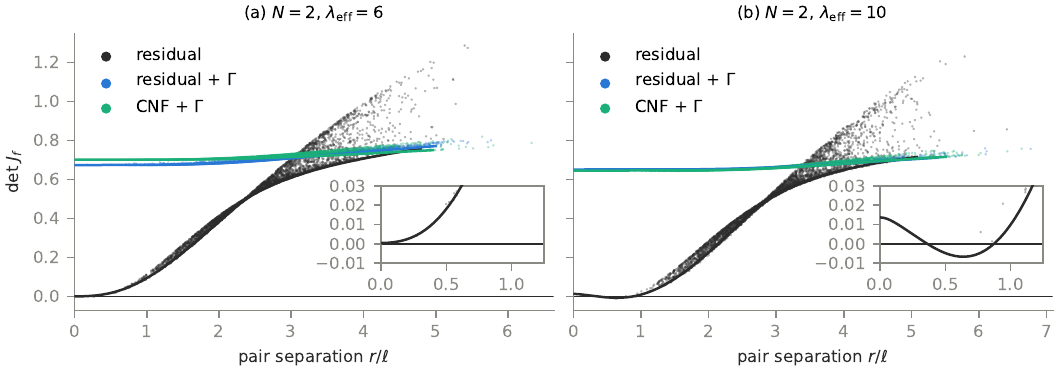}
    \caption{Jacobian determinant $\det J_f$ of the coordinate map $f$ after training, as a function of the separation $r$ between $N = 2$ electrons, at coupling strength (a) $\lambda_\textrm{eff} = 6$ and (b) $\lambda_\textrm{eff} = 10$. The map is folded where $\det J_f < 0$. The pair map $\Gamma$ is an invertible map that provides the Coulomb hole (Sec.~\ref{sec:pair-map}). The models, described in Sec.~\ref{sec:models}, are the residual map (black), adapted from Ref.~\cite{electron-gas}, and the compositions of $\Gamma$ with the residual map (blue) and with the CNF (green). For the models with $\Gamma$, $\det J_f$ does not include the contribution of $\Gamma$. Points show the samples at the end of training. Lines show the minimum of $\det J_f$ over the orientation of the pair, with the center of mass at the center of the trap. Separations are in units of the oscillator length $\ell$. Insets enlarge the same data for pair separation $0 \leq r/\ell \leq 1.25$. Note that the two models with $\Gamma$ nearly overlap in (b). Without $\Gamma$, the residual map produces the Coulomb hole by making $\det J_f$ small at small separations, which brings it close to a fold in (a) and past one in (b), whereas with $\Gamma$, $\det J_f$ is nearly independent of the separation and never approaches a fold.}
    \label{fig:contact}
\end{figure*}

\begin{figure*}[!t]
    \centering
    \includegraphics[width=\textwidth]{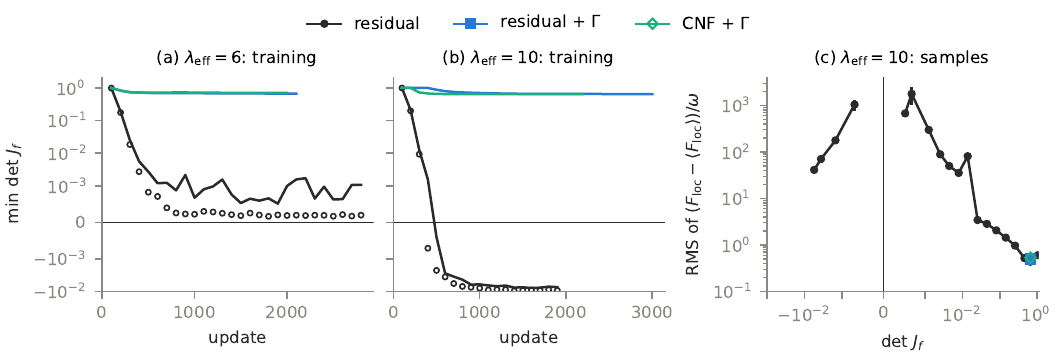}
    \caption{Fold pressure, the tendency of training to drive the Jacobian determinant $\det J_f$ of the coordinate map toward zero (Sec.~\ref{sec:pressure}), for $N = 2$ electrons with and without the pair map $\Gamma$. The models are as in Fig.~\ref{fig:contact}. Panels (a) and (b) show the minimum of $\det J_f$ during training at coupling strength $\lambda_\textrm{eff} = 6$ and 10, over the samples in each interval of 100 updates (lines). For the residual map without $\Gamma$, they also show the minimum found by the fold search (open markers), which looks for lower values of $\det J_f$ starting from the samples (Sec.~\ref{sec:training}). Panel (c) shows the root mean square deviation of the local free energy $F_\textrm{loc}$ from its mean as a function of $\det J_f$, over the evaluation samples at $\lambda_\textrm{eff} = 10$. Error bars show the standard error and are omitted for bins with a single sample. The axes for $\det J_f$ are linear between $-10^{-3}$ and $10^{-3}$ and logarithmic outside of this range. For the models with $\Gamma$, $\det J_f$ does not include the contribution of $\Gamma$. Note that the two models with $\Gamma$ nearly overlap in (a) and (b), and both appear as a single point in (c) since all of their samples fall into a single bin. Without $\Gamma$, training drives the residual map close to a fold in (a) and past one in (b), and (c) shows that $F_\textrm{loc}$ fluctuates most strongly near the fold. In contrast, when composed with $\Gamma$, both models remain well away from a fold, and $F_\textrm{loc}$ fluctuates much less.}
    \label{fig:folds_n2}
\end{figure*}

\begin{table*}[!t]
    \caption{Free energy estimates for $N = 2$ electrons at coupling strength $\lambda_\textrm{eff} = 6$ and 10, with and without the pair map $\Gamma$. The models are as in Fig.~\ref{fig:contact}. The columns give the Monte Carlo estimate $\hat F_\textrm{MC}$ of the ensemble free energy $F_\textrm{ens}$, its error relative to the exact free energy $F_\textrm{exact} = F(\rho_\beta)$ (rows labeled ``Exact''), the variance of the local free energy $F_\textrm{loc}$, and the minimum of the Jacobian determinant $\det J_f$ found by the fold search. A negative minimum of $\det J_f$ shows a fold. For the models with $\Gamma$, $\det J_f$ does not include the contribution of $\Gamma$. Uncertainties are one standard error. Energies are in units of $\omega$, the level spacing of the trap. For the folded map at $\lambda_\textrm{eff} = 10$, the exact variance is infinite, so the reported variance and standard error are only indicative. Including $\Gamma$ reduces the error at both couplings, and at $\lambda_\textrm{eff} = 10$ it reduces the variance by more than two orders of magnitude. The residual map and the CNF then agree to within $0.005\,\omega$, and the CNF, which is invertible by construction, guarantees the variational bound.}
    \label{tab:n2}
    \begin{ruledtabular}
    \begin{tabular}{clcccc}
        \rule{0pt}{2.6ex}$\lambda_\textrm{eff}$ & Model & $\hat F_\textrm{MC}/\omega$ & $(\hat F_\textrm{MC} - F_\textrm{exact})/\omega$ & $\mathrm{Var}(F_\textrm{loc})/\omega^2$ & min $\det J_f$ \\
        \hline
        \rule{0pt}{2.6ex}6 & Exact & 5.083 & & & \\
        6 & Residual & $5.313 \pm 0.001$ & $0.230 \pm 0.001$ & 0.324 & $1.9 \times 10^{-4}$ \\
        6 & Residual + $\Gamma$ & $5.309 \pm 0.001$ & $0.226 \pm 0.001$ & 0.258 & 0.67 \\
        6 & CNF + $\Gamma$ & $5.310 \pm 0.001$ & $0.227 \pm 0.001$ & 0.385 & 0.70 \\
        \hline
        \rule{0pt}{2.6ex}10 & Exact & 6.600 & & & \\
        10 & Residual & $6.991 \pm 0.008$ & $0.391 \pm 0.008$ & 36.5 & $-9.3 \times 10^{-3}$ \\
        10 & Residual + $\Gamma$ & $6.894 \pm 0.001$ & $0.294 \pm 0.001$ & 0.250 & 0.65 \\
        10 & CNF + $\Gamma$ & $6.890 \pm 0.001$ & $0.289 \pm 0.001$ & 0.281 & 0.65 \\
    \end{tabular}
    \end{ruledtabular}
\end{table*}

Sections~\ref{sec:results-pressure} and \ref{sec:results-remedy} consider $N = 2$, where the exact free energy is available and the pair map can be used. Section~\ref{sec:results-pressure} relates folds in the residual map to the Coulomb hole, and Sec.~\ref{sec:results-remedy} tests the remedy proposed in Sec.~\ref{sec:pressure}. Section~\ref{sec:results-n4} then turns to $N = 4$, to show that folds also form in a larger system.

\subsection{Fold pressure without the pair map}\label{sec:results-pressure}

We begin with the residual map, shown in black in Figs.~\ref{fig:contact} and \ref{fig:folds_n2} and in the rows of Table~\ref{tab:n2} labeled ``Residual''. At $\lambda_\textrm{eff} = 2$ (not shown), the minimum of $\det J_f$ during training levels off at 0.15, well away from a fold, so we focus on the stronger couplings. Figure~\ref{fig:contact} shows $\det J_f$ after training as a function of the separation between the electrons. For this map, $\det J_f$ decreases at small separations, as expected when it approximates the Coulomb hole. At $\lambda_\textrm{eff} = 6$, it falls nearly to zero at contact [Fig.~\ref{fig:contact}(a)]. At $\lambda_\textrm{eff} = 10$, it becomes negative at separations between about $0.4\,\ell$ and $0.9\,\ell$ and is positive again at contact, so the map has folded in a ring around contact [Fig.~\ref{fig:contact}(b)]. In both cases the map reduces the probability density near contact, but since it is smooth, it cannot produce the cusp (see Sec.~\ref{sec:pair-map}).

Figures~\ref{fig:folds_n2}(a) and \ref{fig:folds_n2}(b) show how the minimum of $\det J_f$ evolves during training. Although the residual map starts close to the identity, it is driven toward a fold. At $\lambda_\textrm{eff} = 6$, the minimum over the samples falls by three orders of magnitude during training, and the fold search (open markers) levels off at about $2 \times 10^{-4}$, so the map approaches a fold without crossing it. Of two additional random seeds, one ends at $3 \times 10^{-3}$ and the other folds marginally, with a final value of $-3 \times 10^{-4}$. At $\lambda_\textrm{eff} = 10$, the map folds within the first 500 updates and remains folded, as it does for both additional seeds. The orthogonality of the transformed states can thus be lost in the course of ordinary training, and with it the guarantee that $F_\textrm{ens}$ is an upper bound.

Figure~\ref{fig:folds_n2}(c) shows that at $\lambda_\textrm{eff} = 10$, the largest fluctuations of the local free energy occur where $\det J_f$ is close to zero on either side of the fold, in agreement with Sec.~\ref{sec:estimates}. The fold has a visible effect on the statistics of the estimate; the variance of the local free energy (reported in Table~\ref{tab:n2}) is $36.5\,\omega^2$, compared with $0.324\,\omega^2$ at $\lambda_\textrm{eff} = 6$. For the two additional seeds the variance is 33.5 and $103\,\omega^2$, which illustrates how unreliable the sample variance becomes when the exact variance is infinite. We do not observe an underestimate of the exact free energy for any coupling tested.

\subsection{Removing fold pressure with the pair map}\label{sec:results-remedy}

\begin{figure*}[!t]
    \centering
    \includegraphics[width=\textwidth]{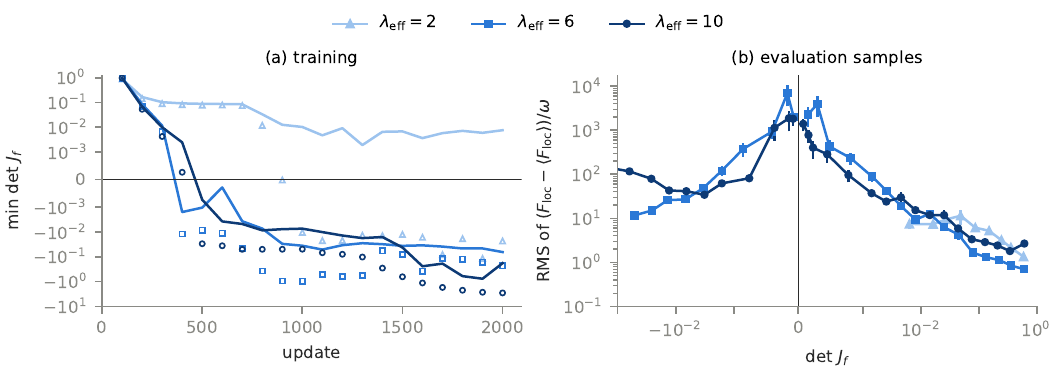}
    \caption{Folds in the residual map for $N = 4$ electrons, two of each spin, trained without the pair map $\Gamma$, since our formulation of $\Gamma$ is specific to two electrons. Each run was trained for a fixed 2000 updates and is not converged, since the aim is only to test for folds (Sec.~\ref{sec:training}). Panel (a) shows the minimum of the Jacobian determinant $\det J_f$ during training at coupling strength $\lambda_\textrm{eff} = 2$, 6 and 10, over the samples in each interval of 100 updates (lines). Open markers show the minimum found by the fold search. Panel (b) shows the root mean square deviation of the local free energy $F_\textrm{loc}$ from its mean as a function of $\det J_f$, over the evaluation samples. Axes and error bars are as in Fig.~\ref{fig:folds_n2}. As for $N = 2$, training drives the map toward a fold, but here it folds at all three couplings, and (b) shows that $F_\textrm{loc}$ again fluctuates most strongly near the fold. At $\lambda_\textrm{eff} = 2$, the fold is found only by the fold search, since no evaluation sample lies in the folded region.}
    \label{fig:folds_n4}
\end{figure*}

\begin{table*}[!t]
    \caption{Free energy estimates for $N = 4$ electrons at coupling strength $\lambda_\textrm{eff} = 2$, 6 and 10, for the residual map without the pair map after 2000 updates (Fig.~\ref{fig:folds_n4}). The columns give the Monte Carlo estimate $\hat F_\textrm{MC}$ of the ensemble free energy $F_\textrm{ens}$, the variance of the local free energy $F_\textrm{loc}$, the minimum of the Jacobian determinant $\det J_f$ over the evaluation samples and from the fold search, and the number of the 409{,}600 evaluation samples in the folded region. A negative minimum of $\det J_f$ shows a fold. Uncertainties are one standard error. Energies are in units of $\omega$. The map is folded at all three couplings, although at $\lambda_\textrm{eff} = 2$ the fold is found only by the fold search. Since the maps are folded, the estimates have no variational guarantee, and their standard errors and variances are only indicative.}
    \label{tab:n4}
    \begin{ruledtabular}
    \begin{tabular}{cccccc}
        \rule{0pt}{2.6ex}$\lambda_\textrm{eff}$ & $\hat F_\textrm{MC}/\omega$ & $\mathrm{Var}(F_\textrm{loc})/\omega^2$ & min $\det J_f$ (samples) & min $\det J_f$ (search) & Folded samples \\
        \hline
        \rule{0pt}{2.6ex}2 & $13.014 \pm 0.006$ & 13.5 & $5.8 \times 10^{-3}$ & $-0.10$ & 0 \\
        6 & $23.467 \pm 0.037$ & 566 & $-0.052$ & $-0.23$ & 1772 \\
        10 & $32.498 \pm 0.033$ & 461 & $-0.65$ & $-2.9$ & 2101 \\
    \end{tabular}
    \end{ruledtabular}
\end{table*}

We now turn to the compositions of $\Gamma$ with the residual map and the CNF, shown in blue and green in Figs.~\ref{fig:contact} and \ref{fig:folds_n2} and in the rows of Table~\ref{tab:n2} labeled ``Residual + $\Gamma$'' and ``CNF + $\Gamma$''. Including the pair map removes the fold pressure. For both models, $\det J_f$ is nearly independent of the separation (Fig.~\ref{fig:contact}), since $f$ no longer has to produce the Coulomb hole. The Jacobian determinant of the full map $f \circ \Gamma$ is still small near contact, since the full map still produces the hole: at $\lambda_\textrm{eff} = 10$, it falls to about $10^{-5}$. However, this is due to the factor $e^{2u}$ in \eqref{eq:pair_jacobian}, which is positive for any choice of parameters. Only $f$ can fold, and $\det J_f$ remains well away from zero: during training, its minimum levels off between 0.65 and 0.70 for both models [Figs.~\ref{fig:folds_n2}(a) and \ref{fig:folds_n2}(b)].

Compared with the residual map without $\Gamma$ (Table~\ref{tab:n2}), the free energy improves slightly at $\lambda_\textrm{eff} = 6$, and at $\lambda_\textrm{eff} = 10$ its error is reduced by about a quarter and the variance of the local free energy by a factor of more than 100. The error that remains is nearly the same for both models, and is likely due mainly to the base states, which they share. For the residual map with $\Gamma$, two additional random seeds at each coupling give errors within $0.005\,\omega$ of these values, and the minimum of $\det J_f$ remains above 0.5.

The CNF avoids folds altogether, but it is still subject to fold pressure. For a CNF, $\log \det J_f$ is the integral of the divergence of the vector field along the trajectory \cite{chen2018node}, so a small value of $\det J_f$ requires a strongly contracting field. Without $\Gamma$, the numerical integration therefore becomes more expensive as $\det J_f$ decreases. In a run at $\lambda_\textrm{eff} = 6$, the minimum of $\det J_f$ fell to 0.05 and the number of solver steps grew from one to between seven and nine, close to our limit of ten, within the first 400 updates. Each update then cost about five times as much as with $\Gamma$. The trained model was also less accurate than any other at this coupling, with an error of $0.290\,\omega$ and a variance of $3.7\,\omega^2$. With $\Gamma$, the CNF trains without difficulty, with the solver taking a single step in nearly all updates. Its free energy agrees with that of the residual map with $\Gamma$ to within $0.005\,\omega$, at about twice the cost per update, while guaranteeing the variational bound.

\subsection{Folds in a larger system}\label{sec:results-n4}

Finally, we consider $N = 4$, shown in Fig.~\ref{fig:folds_n4} and Table~\ref{tab:n4}. Since our formulation of the pair map is specific to two electrons, we train the residual map without it. Figure~\ref{fig:folds_n4}(a) shows that the minimum of $\det J_f$ again decreases toward zero, and the map folds at all three couplings. In each case the fold appears within the first 900 updates and persists until the end of training. For $N = 2$ at $\lambda_\textrm{eff} = 10$, the runs trained to convergence likewise fold within the first 500 updates and remain folded, which suggests that the folds for $N = 4$ are not an artifact of the shorter training. Figure~\ref{fig:folds_n4}(b) shows that the fluctuations of the local free energy tend to grow as $\det J_f$ approaches zero, in agreement with Sec.~\ref{sec:estimates}.

Table~\ref{tab:n4} gives the estimates of $F_\textrm{ens}$ after the final update. At $\lambda_\textrm{eff} = 6$ and 10, 1772 and 2101 of the 409{,}600 evaluation samples lie in the folded region. At $\lambda_\textrm{eff} = 2$ none do, although the fold search finds a fold in the trained map. The estimates are not converged values, and as for the folded map with $N = 2$, they have no variational guarantee and their error bars are only indicative. Individual batches can deviate strongly: at $\lambda_\textrm{eff} = 6$, one batch near update 1200 gives an estimate of about $3800\,\omega$, while the median of the batch estimates around that update is $23.6\,\omega$. Such deviations are expected from the heavy tail of the local energy past a fold (see Sec.~\ref{sec:estimates}).

As for $N = 2$, the smallest values of $\det J_f$ over the evaluation samples tend to occur where electrons of opposite spin are closer together. Although more than one effect may contribute, this suggests that fold pressure is not specific to two electrons, and motivates generalizing $\Gamma$ to larger systems.

\section{Discussion}\label{sec:discussion}

\paragraph{Role of the pair map.} The base states lack the Coulomb hole, so the coordinate map must produce it, most directly by having a small Jacobian determinant near contact. The pair map is well suited to this, since it has only two parameters and is invertible for any choice of them. It also introduces a Jastrow factor without the loss of orthogonality that results from multiplying the base states by one. This factor provides the cusp, which a smooth map cannot produce on its own, and this may contribute to the improvement in the free energy for $N = 2$ at $\lambda_\textrm{eff} = 10$. The network is then left to learn the remaining correlations, which in our experiments do not require a small determinant. More generally, short-range structure that is known in advance can be built into a simple invertible map instead of being learned. This is useful whether or not $f$ is a flow: it keeps a residual map away from a fold, and it keeps a CNF inexpensive to integrate.

\paragraph{Choice of coordinate map.} With the pair map, the choice between a residual map and a CNF is a tradeoff between cost and rigor. In our experiments the two reach nearly the same accuracy, and the residual map costs about half as much per update. However, its invertibility can be tested but not established, since a fold search can miss a fold. Monitoring the minimum of $\det J_f$ over the samples is nonetheless a useful diagnostic. It adds almost no cost, since $\det J_f$ is already computed in order to evaluate the wavefunction, and it can reveal fold pressure before a fold forms. In contrast, the CNF guarantees the variational bound. It can also be sampled by applying the inverse map to samples of the base states, which do not change during training and can be sampled exactly \cite{freedman2024theoretical}. For an unconstrained residual map, the Markov chains must instead follow $|\Psi_K|^2$ as it changes (see Ref.~\cite{cochran2026cnf} for further discussion).

\paragraph{Limitations and scope.} The main limitation of this work is that our formulation of the pair map is specific to two electrons. Our experiments with $N = 4$ show that folds also form in a larger system, but they do not isolate the cause, and we did not train a CNF in this case. In addition, for $N = 2$, where the exact value is available, none of our estimates fell below it, including those of the folded maps. However, every estimate lies at least $0.2\,\omega$ above the exact value, so a fold could lower an estimate by a smaller amount without making it an underestimate. Underestimates therefore cannot be ruled out for more accurate models.

Finally, our experiments are limited to small systems. For $N = 2$, the small size allows us to compare with the exact free energy and to relate the folds directly to the separation between the electrons. The results of Sec.~\ref{sec:folds} hold for any number of particles, but the extent to which folds occur in larger systems must be determined by experiment. References~\cite{electron-gas, li2025hugoniot} consider up to 57 electrons and 54 hydrogen atoms, respectively. Calculations of this size are beyond the scope of this work, and our results should not be taken as an assessment of them. We chose conditions that favor folds, including strong coupling and unpolarized electrons. In contrast, the electron gas in Ref.~\cite{electron-gas} is spin-polarized, so the base states already provide a Fermi hole between every pair of electrons. The hydrogen in Ref.~\cite{li2025hugoniot} is unpolarized, but differs from our system in other ways and is outside the scope of our experiments. Our aim is to provide the means to recognize folds where they do occur, and a first step toward preventing them.

\paragraph{Future directions.} An invertible coordinate map with $\det J_f > 0$ can deform the nodal surface of each base state but cannot change its topology, so each transformed state $\Psi_K$ has the same number of nodal domains as $\Phi_K$ \cite{cochran2026cnf}. Extensions of this work include: (i) determining whether the base states have the same nodal topology as the interacting eigenstates that the transformed states approximate, since an invertible map preserves nodal topology; (ii) building the base states from mean-field orbitals, such as Hartree-Fock orbitals as in Ref.~\cite{li2025hugoniot}, rather than non-interacting ones, so that the base states already include part of the interaction; (iii) generalizing the pair map to more than two particles while maintaining its invertibility, starting from the many-particle form of the transformation in Ref.~\cite{feldmeier1998}; and (iv) studying fold pressure in larger systems, including periodic ones.

\section{Conclusion}\label{sec:conclusion}

We have shown that the variational bound in neural canonical transformations depends on the invertibility of the coordinate map, and that an unconstrained residual map can lose this property during training by developing a fold. Such a fold need not be apparent from Monte Carlo estimates, although the true variance of the estimator is infinite in the case of a fold. For electrons in a harmonic trap, we attribute the folds to the Coulomb hole, which the map must learn and which drives its Jacobian determinant toward zero. For two electrons, a simple invertible map that provides the hole with the correct cusp removes this tendency, improving the free energy at strong coupling and reducing the variance by a factor of over 100. A CNF can replace the residual map with matching accuracy, which restores the variational bound. For four electrons, the residual map folds at every coupling tested.

\section*{Data availability}

The code and data for this paper, including the trained models, are openly available \cite{cochran2026code}.

\section*{AI use disclosure}

The authors acknowledge the use of Claude (Anthropic) for code development, checks of derivations, and manuscript preparation. The authors designed and carried out the research.

\appendix

\section{Proofs}\label{app:proofs}

\begin{proof}[Proof of Proposition~\ref{prop:folds}]
    For a proper Lipschitz map $f$, the sum
    \begin{equation}\label{eq:degree}
        \sum_{x \,:\, f(x) = z} \sgn \det J_f(x)
    \end{equation}
    takes the same value for almost every $z$, where each term is equal to $\pm 1$. This value is called the degree of $f$, and it is unchanged when $f$ is deformed continuously through proper maps \cite{fonseca-gangbo}. The maps $x + t g(x)$ with $t \in [0,1]$ deform the identity into $f$, and they are all proper since $g$ is bounded, so $f$ has degree one. Since its degree is nonzero, $f$ is onto.

    If $\det J_f \geq 0$ almost everywhere, then for almost every $z$ each term in \eqref{eq:degree} equals $+1$, so there is exactly one term and $N_f(z) = 1$. Otherwise, $\det J_f < 0$ on a set of positive measure, whose image also has positive measure by the area formula. For almost every $z$ in the image, at least one term in \eqref{eq:degree} equals $-1$. At least two must then equal $+1$, so $N_f(z) \geq 3$.
\end{proof}

\begin{proof}[Proof of Theorem~\ref{thm:bound}]
    Assume that $N_{\max}$ is finite, since otherwise there is nothing to prove.
    Let $\hat\mu = \{(p_j, |\hat\Psi_j\rangle)\}_{j \in I}$ be the ensemble with the same probabilities, but with the normalized states $|\hat\Psi_j\rangle = |\Psi_j\rangle / \|\Psi_j\|$. By \eqref{eq:density}, $\rho_{\hat\mu} = \rho_\mu$, so $F_\textrm{ens}(\hat\mu) = F_\textrm{ens}(\mu)$. Let $E_j = \langle \hat\Psi_j | H | \hat\Psi_j \rangle$, so that
    \begin{equation}
        F_\textrm{ens}(\mu) = F_\textrm{ens}(\hat\mu) = \sum_j p_j \big(E_j + T \log p_j\big).
    \end{equation}
    By \eqref{eq:gibbs_variational}, applied to a system with energy levels $E_j$, the right side is at least $-T \log \sum_j e^{-\beta E_j}$. To bound this sum, let $|k\rangle$ denote the eigenstates of $H$, with energies $\varepsilon_k$. Each $E_j = \sum_k |\langle k | \hat\Psi_j \rangle|^2 \varepsilon_k$ is an average, since the weights sum to one, so Jensen's inequality for the convex function $e^{-\beta x}$ gives $e^{-\beta E_j} \leq \langle \hat\Psi_j | e^{-\beta H} | \hat\Psi_j \rangle$. Together, these give
    \begin{equation}\label{eq:proof_bound}
        F_\textrm{ens}(\mu) \geq -T \log \sum_j \langle \hat\Psi_j | e^{-\beta H} | \hat\Psi_j \rangle.
    \end{equation}

    It remains to bound the sum on the right. Setting $\Phi = \Phi'$ in \eqref{eq:area} gives $\|\Phi\|^2 \leq \|V_f \Phi\|^2 \leq N_{\max} \|\Phi\|^2$, since $1 \leq N_f \leq N_{\max}$ almost everywhere. The lower bound implies that $\|\Psi_j\| \geq 1$, and the upper bound that $V_f V_f^\dagger \leq N_{\max} \mathds{1}$, where $\mathds{1}$ is the identity and $A \leq B$ means that $B - A$ is positive semidefinite. Since the base states are orthonormal,
    \begin{equation}
        \begin{aligned}
            \sum_j |\hat\Psi_j \rangle \langle \hat\Psi_j| &\leq \sum_j |\Psi_j \rangle \langle \Psi_j| \\
            &= V_f \Big( \sum_j |\Phi_j\rangle\langle\Phi_j| \Big) V_f^\dagger \\
            &\leq V_f V_f^\dagger \leq N_{\max} \mathds{1}.
        \end{aligned}
    \end{equation}
    Since the sum in \eqref{eq:proof_bound} equals $\Tr\big(e^{-\beta H} \sum_j |\hat\Psi_j\rangle\langle\hat\Psi_j|\big)$ and $e^{-\beta H}$ is positive, it is therefore at most $N_{\max} \Tr(e^{-\beta H}) = N_{\max} Z$. The result follows since $F(\rho_\beta) = -T \log Z$.
\end{proof}

\section{Energy near a fold}\label{app:energy}

As in Sec.~\ref{sec:bound}, let $D = \det J_f$, and assume that $f$ and the base states are smooth and that the second derivatives of $D$ are bounded.

\paragraph{Maps without a fold.} Suppose that $D \geq 0$ everywhere. We show that $|\nabla D|^2$ is at most proportional to $D$, so that the kinetic energy term \eqref{eq:fold_kinetic} remains bounded. Let $M > 0$ bound the magnitude of the eigenvalues of the Hessian of $D$. By Taylor's theorem,
\begin{equation}
    0 \leq D(x + y) \leq D(x) + \nabla D(x) \cdot y + \frac{M}{2} |y|^2
\end{equation}
for all $x$ and $y$. Taking $y = -\nabla D(x)/M$ gives $|\nabla D|^2 \leq 2MD$.

\paragraph{Estimates past a fold.} Suppose now that $f$ has a generic fold, and let $\delta$ denote the distance to the surface $D = 0$. Near this surface $|D| \propto \delta$, so $|\Psi_j| \propto \delta^{1/2}$. The potential $U$ is finite near a generic fold, so the local energy is dominated by its kinetic part, which behaves as
\begin{equation}\label{eq:fold_local_energy}
    \frac{(H\Psi_j)(x)}{\Psi_j(x)} \sim -\frac{1}{2} \, \frac{1}{\delta^{1/2}} \, \frac{\partial^2}{\partial \delta^2} \, \delta^{1/2} = \frac{1}{8 \delta^2}.
\end{equation}
The local energy thus diverges at the fold, but samples rarely fall close to it. Since $|\Psi_j|^2 \propto \delta$, a sample falls within distance $\delta_0$ of the fold with probability proportional to $\int_0^{\delta_0} \delta \, d\delta \propto \delta_0^2$. By \eqref{eq:fold_local_energy}, the local energy exceeds a threshold $\tau$ when $\delta < (8\tau)^{-1/2}$, so the probability that it does so is proportional to $1/\tau$. This tail is heavy enough to make the mean infinite, since $\int^\infty d\tau/\tau$ diverges. Among $n$ samples, the expected number that exceed $\tau$ is proportional to $n/\tau$, so the largest is typically of order $n$. The sample average therefore behaves as the mean cut off at this value, which grows as $\int^n d\tau/\tau \sim \log n$. Thus, although the mean of the local energy is infinite, an estimate from $n$ samples is finite and grows only as $\log n$, too slowly to reveal the fold.

\section{Behavior at contact}\label{app:contact}

The pair map $\Gamma$ is not smooth where two electrons meet, since it depends on the distance $r$ between them. Here we check that the results of Sec.~\ref{sec:folds} still apply.

\paragraph{Orthogonality and the variational bound.} These results require only that the coordinate map is locally Lipschitz and, for a flow, that its inverse is as well. For $\Gamma$, the Jacobian has eigenvalues 1 for the center of mass, $s'(r)$ for the radial direction and $s(r)/r$ for the directions orthogonal to it. Since $-\kappa a \leq u \leq 0$, it follows from \eqref{eq:pair_map} that $e^{-2\kappa a/d} \leq s(r)/r \leq 1$, and then from \eqref{eq:pair_jacobian} that $e^{-2\kappa a} \leq s'(r) \leq e^{2\kappa a (d-1)/d}$. The eigenvalues are thus bounded above and away from zero, so $\Gamma$ and $\Gamma^{-1}$ are Lipschitz.

\paragraph{Energy.} The residual map and the CNF are smooth, so Sec.~\ref{sec:bound} applies to $f$ directly. Composing with $\Gamma$ does not change whether the energy is finite. Since the eigenvalues of $J_\Gamma$ and the factor $e^{u(r)}$ are bounded above and away from zero, and $\nabla e^{u(r)}$ is bounded, it follows from \eqref{eq:composition} that $\Psi_j$ has finite kinetic energy if and only if $V_f \Phi_j$ does.

\section{Experimental details}\label{app:details}

\paragraph{Implementation.} The models are implemented in double precision using JAX \cite{jax2018github} and Equinox \cite{kidger2021equinox}. Laplacians are computed by the Forward Laplacian method \cite{Li2024}, as implemented in folx \cite{gao2023folx}. For the CNF, the kinetic energy is computed using the augmented dynamics of Ref.~\cite{cochran2026cnf}. The CNF is integrated using the Tsit5 method in Diffrax \cite{kidger2021on}, with relative and absolute tolerances of $10^{-5}$ and $10^{-7}$ and at most ten steps per solve.

\paragraph{Architecture.} Each electron $i$ has position $x_i$ and spin $\sigma_i = \pm 1$, and we write $x_{ij} = x_i - x_j$. The network starts from the features
\begin{equation}
    \begin{aligned}
        h_i^0 &= \big(x_i/\ell, \; \sigma_i\big), \\
        h_{ij}^0 &= \Big(x_{ij}/\ell, \; \sqrt{1 + |x_{ij}|^2}\,/\ell, \; \sigma_i \sigma_j\Big),
    \end{aligned}
\end{equation}
and computes
\begin{equation}
    \begin{aligned}
        h_i^1 &= \tanh\big(W_1 [h_i^0, \langle h^0 \rangle, \langle h_i^0 \rangle] + b_1\big), \\
        h_{ij}^1 &= \tanh\big(W_0 h_{ij}^0 + b_0\big), \\
        h_i^2 &= h_i^1 + \tanh\big(W_2 [h_i^1, \langle h^1 \rangle, \langle h_i^1 \rangle] + b_2\big), \\
        g_\theta(x)_i &= \ell \, (W_3 h_i^2 + b_3),
    \end{aligned}
\end{equation}
where $\langle h^0 \rangle$ and $\langle h^1 \rangle$ are the means of $h_j^0$ and $h_j^1$ over all electrons $j$, $\langle h_i^0 \rangle$ and $\langle h_i^1 \rangle$ are the means of $h_{ij}^0$ and $h_{ij}^1$ over $j$, and brackets denote concatenation. Compared with Ref.~\cite{electron-gas}, the periodic features are replaced by positions and separations in the open trap, the spins are included, and the activation is $\tanh$, which keeps $g_\theta$ bounded. The distance $|x_{ij}|$ is replaced by $\sqrt{1 + |x_{ij}|^2}$, where 1 is the Bohr radius, so that $g_\theta$ is smooth where electrons meet. Since the features of electrons of the same spin enter symmetrically, $g_\theta$ is equivariant under their permutations.

\paragraph{Initialization.} The network weights are drawn from a normal distribution with standard deviation 0.01, with zero biases, and the initial $p$ is the Boltzmann distribution of the base states at temperature $T$. The initial values of $a$ and $L$ minimize the free energy over the 30 lowest base states, with $f$ equal to the identity.

\paragraph{Sampling.} Before each update, we propose a new state $K$ drawn from $p$, followed by the 30 Metropolis steps of Sec.~\ref{sec:training}, in which all electrons are moved at once by Gaussian displacements. The width of the displacements is adapted toward an acceptance rate of one half. Before training, each chain is started from an exact sample of $p_K |\Phi_K|^2$ and equilibrated by 20 rounds of a state proposal followed by 25 Metropolis steps.

\paragraph{Optimization.} The parameters of $f$ are updated by stochastic reconfiguration, where the eigenvalues of the overlap matrix of the log-derivatives are cut off smoothly below $10^{-4}$ times the largest. The parameters of $p$ follow the natural gradient, which is available in closed form for a softmax, with twice the learning rate. The norm of each update is limited to 0.1. As is standard in variational Monte Carlo \cite{ferminet}, the local energies, or local free energies for $p$, are clipped in the gradients at five mean absolute deviations from the mean. All reported values are unclipped.

\paragraph{Evaluation.} After training, we continue the Metropolis chains with frozen parameters, discard the first 100 batches of 4096 samples, and use the next 100. Standard errors are computed from 20 contiguous blocks of batches.

\paragraph{Fold search.} Starting from a set of configurations, we minimize $\det J_f$ by 300 steps of normalized gradient descent, with a step length of $0.1\,\ell$ that decreases by one percent per step, keeping each electron within the largest distance from the center of the trap among the samples. The starting points are the 64 samples with the smallest $\det J_f$, together with the 64 configurations with the smallest $\det J_f$ obtained from the samples by moving one randomly chosen pair of electrons to a random separation below $\ell$. For the residual maps, the search is run every 100 updates during training. For the trained models, the 64 evaluation samples with the smallest $\det J_f$ are added to the samples from which the starting points are chosen.

\paragraph{Exact reference.} For $N = 2$, the Hamiltonian separates into center-of-mass and relative parts. The center of mass is a two-dimensional harmonic oscillator with levels $\omega(n+1)$, each $(n+1)$-fold degenerate. Since the electrons have opposite spin, the relative wavefunction has no exchange symmetry, so every angular momentum $m$ contributes, and $\pm m$ are degenerate. For each $m$, we solve the radial equation of the relative motion by finite differences on a uniform grid with a hard wall between $14.5\,\ell$ and $16.3\,\ell$, depending on the coupling, and apply Richardson extrapolation to the eigenvalues from 4000 and 8000 grid points. We include all levels within $40\,T$ of the ground state, since the Boltzmann factor of each omitted level is below $e^{-40}$ relative to that of the ground state.

\bibliography{references}

\end{document}